\documentclass[reqno,12pt]{amsart}
\usepackage{fullpage}
\usepackage{amsfonts}
\usepackage{amssymb}

\usepackage{tikz}

\numberwithin{equation}{section}
\def\Rnum{\mathbb{R}}

\def\Nnum{\mathbb{N}}

\def\sgn{{\rm sgn}}
\def\spans{{\rm span}}

\def\X{\mathrm{X}}
\def\symmop{S}
\def\functop{P}
\def\Dop{\mathcal{D}}

\def\S{\mathcal{S}}
\def\alg#1{\mathfrak{#1}}

\newtheorem{prop}{Proposition}
\newtheorem{thm}{Theorem}
\newtheorem{cor}{Corollary}

\newtheorem{defn}{Definition}

\def\Ref#1{Ref.~\cite{#1}}

\def\ie/{i.e.}
\def\eg/{e.g.}

\allowdisplaybreaks[3]

\begin{document}

\title{Local and nonlocal symmetry operators\\ of the heat equation} 

\author{
Stephen C. Anco${}^1$
\\\\
D\lowercase{\scshape{epartment}} \lowercase{\scshape{of}} M\lowercase{\scshape{athematics}} \\
K\lowercase{\scshape{yiv}} S\lowercase{\scshape{chool}} \lowercase{\scshape{of}} E\lowercase{\scshape{conomics}} \\
K\lowercase{\scshape{yiv}}, U\lowercase{\scshape{kraine}}
}

\thanks{${}^1$Permanent address:
D\lowercase{\scshape{epartment}} \lowercase{\scshape{of}} M\lowercase{\scshape{athematics and}} S\lowercase{\scshape{tatistics}}, 
B\lowercase{\scshape{rock}} U\lowercase{\scshape{niversity}}, 
S\lowercase{\scshape{t.}} C\lowercase{\scshape{atharines}}, C\lowercase{\scshape{anada}}\kern-1pt
}

\begin{abstract}
A general framework for continuous symmetries of linear PDEs
is developed for the linear heat equation in one dimension. 
Generators of continuous symmetries are formulated in terms of operators on initial data
via the Fourier transform representation of the solution space of the heat equation. 
This allows for straightforwardly deriving the generators of 
all point, contact, and higher-order linear symmetries, 
along with an explicit representation of the their algebra. 
In addition, concrete examples of nonlocal linear symmetry generators 
as well as nonlinear symmetry generators are obtained in terms of 
explicit classes of initial-data operators.
The latter is a new type of symmetry. 
\end{abstract}

\maketitle

\section{Introduction}\label{sec:intro}
\label{intro}

Symmetries are an intrinsic coordinate-free structure of
any given partial differential equation (PDE).
The study of symmetries was begun during the period 1874 to 1897
by S. Lie, who established the conceptual and computational framework for
finding transformation groups that leave a PDE invariant
\cite{Lie1}. 
These transformation groups map solutions into solutions
and are described by point and contact transformations
acting on the independent and dependent variables in the PDE
(and also the derivative variables in the latter case).
S. Lie and subsequent mathematicians focused primarily
on multi-parameter groups whose form is fully characterized in terms of 
an infinitesimal generator.
This symmetry framework was applied to many basic PDEs,
such as the heat equation \cite{Lie2,App}. 

Attention started to shift to the symmetry structure of relativistic field theories
in the first few decades of the 1900s,
motivated from Noether's theorem connecting infinitesimal symmetries to conservation laws. 
By the 1960s,
point symmetries were also studied for numerous PDE systems in fluid mechanics and magnetohydrodynamics. 
Major contributions in these areas were made by the Ukrainian school,
led by W. Fushchych, 
who found and applied the point symmetries
admitted by numerous fundamental PDE systems in theoretical and mathematical physics
\cite{Nik}. 

Starting in the 1970s,
symmetry theory was extended to the study of infinitesimal higher symmetries
in which the generator is expressed in characteristic form acting only on the dependent variables in the PDE system. 
This was motivated by the explosion of work surrounding integrable PDE systems,
exemplified by the Korteweg-de Vries equation, 
which were found to possess an infinite hierarchy of higher symmetries.
Such symmetries can be determined by a straightforward extension of Lie's method
for finding infinitesimal point and contact symmetries. 

Interest also arose in infinitesimal nonlocal symmetries
where the generator involves potentials or other variables
that are nonlocally related to the original variables appearing in a PDE system.
Work on how to find such nonlocal variables systematically
was actively pursued from the 1980s through to the present. 

As emphasized especially by G. Bluman,
an even more general framework can be considered \cite{Blu-book}:
\emph{a symmetry is any transformation of the space of solutions of a PDE system into itself}.
This makes it clear that every PDE admits infinitely many symmetries
beyond point, contact, and higher symmetries. 
The fundamental question in this general symmetry framework is
how to obtain an effective, systematic description of nonlocal symmetries.
In particular, how can all nonlocal symmetries be found and used? 

This question has a natural answer for linear PDEs.
When the solution space of a linear PDE system is given by
a convolution integral in terms of a fundamental solution,
then \emph{all continuous symmetries --- local and nonlocal --- are readily found in an explicit form}.

The present work will explain this framework for the linear heat equation in one dimension
\begin{equation}\label{heat.eqn}
  u_t = u_{xx}
\end{equation}
on $-\infty<x<\infty$, $t\geq0$.
Several main results are obtained:
\begin{itemize}
\item
  all higher local symmetries are derived in a simple, explicit form
\item
  an explicit representation of the algebra of local symmetries is obtained in terms of
  linear operators on initial data
\item
  wide classes of nonlocal symmetries are given in a concrete form 
\item
  examples of nonlinear symmetries, which are completely absent in the set of local symmetries, are derived
\end{itemize}

In Section~\ref{sec:soln}, as a preliminary, 
the solution space of the heat equation will be reviewed
in terms of the well-known fundamental solution and convolution integral. 
In Section~\ref{sec:contin.symms},  
the general definition of continuous symmetries
as transformations of the solution space into itself 
will be introduced in terms of mappings on initial data. 
An alternative formulation will be stated in Fourier space,
where the solution space of the heat equation has
a very explicit and simple characterization
using tempered distributions. 
This has a direct connection with the work by W. Fushchych
on a $\alg{su}(2)\oplus\alg{su}(2)$ Lie algebra of symmetry operators in Fourier space
for linear relativistic field equations 
\cite{Fus.1974,Fus.1978,Fus.Nik.1982,Fus.Nik.1983} (and refs.\ therein). 
In Section~\ref{sec:known.symms},
all of the continuous point symmetries, contact symmetries, and higher local symmetries
of the heat equation will be derived in the preceding general framework.
In Section~\ref{sec:mainresult},
classes of explicit operators that represent generators of nonlocal linear symmetries
as well as generators of nonlinear symmetries are discussed. 
In Section~\ref{sec:remarks},
some concluding remarks are made.
Two appendices contain proofs of two results. 

Known results on local symmetries of the heat equation can be found
in the reference books~\cite{Olv-book,CRC-book,russian-book,Blu.Anc-book}. 
See \Ref{Kov.Pop.2023} for a recent comprehensive review.
For a straightforward exposition of tempered distributions in Fourier theory,
see e.g.\ \Ref{Mul-book}.

\section{Fundamental solution of the heat equation}\label{sec:soln}

The fundamental solution of the heat equation \eqref{heat.eqn} is given by 
\begin{equation}\label{fundamental.soln}
  u(t,x) = \Phi(t,x) = \sqrt{4\pi t}^{-1} \exp(-x^2/(4t)) ,
  \quad
  t>0
\end{equation}
(see e.g.\ \Ref{Eva-book}). 
This solution is smooth and decays to $0$ for large $x$,
while as $t\to 0$,
it approaches the Dirac delta distribution, $\Phi(0^+,x) = \delta(x)$.
In terms of $\Phi(t,x)$,
solutions of the heat equation can be expressed as a convolution integral
\begin{equation}\label{convol}
 u(t,x) = \int_{-\infty}^{\infty} \Phi(t,x-y)  f(y)\,dy = \Phi(t,x) * f(x)
\end{equation}
in terms of initial data $u(0,x) = f(x)$.

The set of solutions of the heat equation
given by the convolution formula \eqref{convol} is very large
and comprises essentially all solutions of physical interest for heat flow.
In particular, the heat polynomials \cite{Ros.Wid} are included.
The fundamental solution is also included 
when initial data defined by distributions are admitted.
A useful general class of initial data to consider will be
the space $\S'(\Rnum)$ of tempered distributions \cite{Red.Sim-book}
which comprise the dual space to the Schwartz space $\S(\Rnum)$ of
smooth functions with rapid decay for large $|x|$
(namely, decaying faster than any negative power of $|x|$). 
Heuristically,
a tempered distribution $f(x)$ satisfies
$\int_{-\infty}^{\infty} f(x) \phi(x) \,dx<\infty$ for all $\phi(x)\in\S(\Rnum)$. 
For example, any polynomial $f(x)$ automatically belongs to $\S'(\Rnum)$,
and the initial data $f(x)=x^n$ yields the heat polynomials 
$u= h_n(t,x) = \Phi(t,x) * x^n$ for $n=0,1,2,\ldots$.
More generally,
any polynomially bounded function $f(x)$ that is locally integrable is in $\S'(\Rnum)$
\cite{Red.Sim-book}. 
A distributional example belonging to $\S'(\Rnum)$ is
the Dirac delta distribution $\delta(x)$,
which yields the fundamental solution $u=\Phi(t,x)$ with initial data $f(x) =\delta(x)$.
Derivatives and integrals of $\delta(x)$, such as $\delta'(x)$ and $\sgn(x)$,
also are distributions that belong to $\S'(\Rnum)$.

\begin{prop}\label{prop:solnsp}
For any $f(x)$ in $S'(\Rnum)$, 
the convolution formula \eqref{convol} gives
a smooth solution $u(t,x)$ of the heat equation on $[0,\infty)\times\Rnum$
with $\|(u(0^+,x) - f(x))\phi(x)\|_{L^1(\Rnum)}=0$ for every $\phi\in\S'(\Rnum)$. 
If $f(x)$ is also in $C^0(\Rnum)$,
then $u(0,x)=f(x)$ holds for all $x$ in $\Rnum$.
(Uniqueness holds for solutions that are exponentially bounded for large $x$.)
\end{prop}

The convolution formula arises from the Fourier transform representation of
solutions of the heat equation (see e.g.\ \cite{Eva-book}). 
Denote the Fourier transform of $u(t,x)$ by 
\begin{equation}\label{FT.u}
 \hat u(t,k) = \int_{-\infty}^{\infty} \exp(-ikx) u(t,x) \,dx . 
\end{equation}
Then the heat equation \eqref{heat.eqn} becomes the first-order linear ODE
\begin{equation}\label{FT.heat.eqn}
  \hat u_t = -k^2\hat u,
\end{equation}  
which has the general solution
$\hat u(t,k) = \hat C(k) \exp(-k^2t)$, 
where $\hat C(k)$ corresponds to the Fourier transform of the initial data,
$\hat u(0,k) = \hat f(k) = \int_{-\infty}^{\infty} \exp(-ikx) f(x) \,dx$.
Equivalently, 
the Fourier transform of the convolution formula \eqref{convol}
yields
\begin{equation}\label{FT.convol}
  \hat u(t,k) = \hat f(k) \exp(-k^2t) 
\end{equation}
where $\exp(-k^2t) = \widehat{\Phi(t,x)}$. 

As is well known in distribution theory (see e.g.\ \Ref{Mul-book,Red.Sim-book}), 
the Fourier transform $\hat f(k)$ of any initial data $f(x)$ in $\S'(\Rnum)$ belongs to $\S'(\Rnum)$,
and conversely,
any $\hat f(k)$ in $\S'(\Rnum)$ is the Fourier transform of some initial data $f(x)$ in $\S'(\Rnum)$.
Thus, Proposition~\ref{prop:solnsp} has the following equivalent formulation.

\begin{prop}\label{prop:FT.solnsp}
The Fourier transform representation of the heat equation with initial data in $\S'(\Rnum)$
is the first-order linear ODE \eqref{FT.heat.eqn} with initial data in $\S'(\Rnum)$. 
\end{prop} 

A useful property for the sequel is that
$\int_{-\infty}^{\infty} u(t,x)\,dx = \hat f(0)$
is a formally conserved integral for solutions of the heat equation,
which physically describes the total amount of heat in the spatial domain
$-\infty<x<\infty$.
This integral is finite when the initial data $f(x)$ is in the subspace
$L^1(\Rnum)$ of $\S'(\Rnum)$.

\section{Continuous symmetries}\label{sec:contin.symms}

From Proposition~\ref{prop:solnsp}, 
any transformation of the solution space of the heat equation into itself
can be expressed through the convolution formula \eqref{convol} as
\begin{equation}\label{map.solnsp.convol}
  u(t,x) = \int_{-\infty}^{\infty} \Phi(t,x-y)  f(y)\,dy
  \to
  u^\dagger(t,x) = \int_{-\infty}^{\infty} \Phi(t,x-y)  f^\dagger(y)\,dy . 
\end{equation}
In particular, since the convolution formula parameterizes
solutions of the heat equation in terms of a (freely specifiable) function
$f(x)$ in the space $\S'(\Rnum)$, 
this transformation \eqref{map.solnsp.convol} simply consists of 
\begin{equation}\label{map.funct}
  f(x)  \to f^\dagger(x)
  \quad\text{with}\quad
  f(x),f^\dagger(x) \in \S'(\Rnum) . 
\end{equation}
Thus, every transformation \eqref{map.funct} describes a symmetry of the heat equation.
Conversely, every symmetry of the heat equation is represented by
a transformation \eqref{map.funct}.

An equivalent formulation is provided by the Fourier transform representation \eqref{FT.convol}. 
Specifically, all symmetries of the heat equation are given by transformations
\begin{equation}\label{map.funct.FT}
  \hat f(k)  \to \hat f^\dagger(k)
  \quad\text{with}\quad
  \hat f(k),\hat f^\dagger(k) \in \S'(\Rnum) 
\end{equation}
where
\begin{equation}
  \hat f(k) = \int_{-\infty}^{\infty} \exp(-ikx) f(x) \,dx . 
\end{equation}

Of most interest are continuous symmetries \cite{Olv-book,Blu.Anc-book,Blu.Che.Anc-book},
since they can be used to characterize invariant solutions
and to map any known solution into a family of solutions,
in analogy with Lie point symmetries and contact symmetries. 

\begin{defn}
A \emph{continuous symmetry} refers to a family of transformations
that contains the identity transformation and that can be differentiated to obtain
an infinitesimal generator whose flow as a vector field recovers the transformations. 
\end{defn}

This general notion of continuous symmetries encompasses, in particular,
Lie symmetries expressed in their well-known characteristic form
\cite{Olv-book,Blu.Anc-book,Blu.Che.Anc-book}
acting on solutions $u(t,x)$
viewed as curves $u(t,x)$ in the space of variables $(t,x,u)$. 
More generally, continuous symmetries as defined here include non-Lie symmetries,
such as nonlocal symmetries involving spatial integrals.

A concrete, explicit formulation of continuous symmetries is most readily expressed
in terms of their associated generators. 
It will be sufficient to consider one-parameter families of transformations of the form 
\begin{equation}\label{infinitesimal.symm.funct}
  f(x)  \to f^\dagger(x;\epsilon) = f(x) + \epsilon\, \symmop(f(x)) + O(\epsilon^2)
\end{equation}
with parameter $\epsilon$,
where $\symmop(\cdot)$ is an operator.
If $\symmop(\cdot)$ is a linear operator,
then the continuous symmetry transformation for all $\epsilon$
is given by formal exponentiation of the generator: 
\begin{equation}\label{symm.S.linear}
  f^\dagger(x;\epsilon) = \exp(\epsilon\, \symmop) f(x)
  = f(x) + \sum_{n\geq 1} \frac{\epsilon^n}{n!} \symmop^n(f(x))
\end{equation}
where $\symmop^n$ denotes the $n$-fold composition of the linear operator $\symmop(\cdot)$.
In the more interesting situation when $\symmop(\cdot)$ is a nonlinear operator,
the continuous symmetry transformation is
defined through a local flow of $f(x)$ as follows.

\begin{thm}\label{thm:symm}
Each continuous symmetry of the heat equation \eqref{heat.eqn}
is given by a local flow 
\begin{equation}\label{symm.S.general}
  \frac{df^\dagger(x;\epsilon)}{d\epsilon} = \symmop(f^\dagger(x;\epsilon)),
  \quad
  f^\dagger(x;0)=f(x)
\end{equation}
with parameter $\epsilon\in\Rnum$,
in terms of an operator $\symmop(\cdot): \S'(\Rnum) \to \S'(\Rnum)$, 
where $f(x)=u(0,x)$ is the initial data for a general solution of the heat equation
given by Proposition~\ref{prop:solnsp}. 
\end{thm}

Note that $\symmop(\cdot)$ may be a linear or nonlinear operator,
a differential or pseudo-differential operator, or a function (linear or nonlinear). 
This indicates the generality of the definition of continuous symmetries.

\begin{cor}\label{cor:symm.generator}
The generator of a continuous symmetry \eqref{symm.S.general}
acting on solutions $u(t,x)$ of the heat equation \eqref{heat.eqn}
is given by
\begin{equation}\label{symm.generator}
  \X u(t,x) := \frac{du^\dagger(t,x)}{d\epsilon} \Big|_{\epsilon=0}
  = \Phi(t,x) * \frac{d u^\dagger(0,x)}{d\epsilon} \Big|_{\epsilon=0}
  = \Phi(t,x) * \symmop(u(0,x)) . 
\end{equation}
\end{cor}

The preceding formulation has a corresponding Fourier transform representation.

\begin{thm}\label{thm:symm.FT}
Continuous symmetries of the heat equation in Fourier space are given by
\begin{equation}\label{symm.general.FT}
  \hat u(t,k) \to \hat u^\dagger(t,k;\epsilon) =
  \exp(-k^2 t) \hat f^\dagger(k;\epsilon)
\end{equation}
where $\hat f^\dagger(k;\epsilon)$ is the local flow with parameter $\epsilon\in\Rnum$, 
\begin{equation}\label{symm.S.FT}
  \frac{d\hat f^\dagger(x;\epsilon)}{d\epsilon} = \tilde\symmop(\hat f^\dagger(x;\epsilon)),
  \quad
  \hat f^\dagger(k;0)=\hat u(0,k) . 
\end{equation}
Here $\tilde \symmop(\cdot):\S'(\Rnum)\to\S'(\Rnum)$ is a Fourier-space operator,
which characterizes the symmetry generator 
\begin{equation}\label{symm.generator.FT}
  \X\hat u(t,k) := \frac{d\hat u^\dagger(t,k;\epsilon)}{d\epsilon} \Big|_{\epsilon=0}
  =  \exp(-k^2t) \tilde\symmop(\hat u(0,k))
  = \widehat{\X u(t,x)} .
\end{equation}
\end{thm}

In particular, $\tilde \symmop(\cdot)$ may be a nonlinear or linear operator,
or a function (linear or nonlinear).
It is related to $\symmop(\cdot)$ in Corollary~\ref{cor:symm.generator} via
\begin{equation}\label{symm.initialdata.FT}
  \widehat{\symmop(f(x))} = \tilde\symmop(\hat f(k)) .
\end{equation}

\subsection{Scaling properties of continuous symmetries}

Due to its linearity, the heat equation \eqref{heat.eqn}
possesses the scaling symmetry
\begin{equation}\label{scaling}
  u(t,x) \to \lambda u(t,x),
\end{equation}
which is a Lie point symmetry with parameter $\lambda$,
where $\lambda=1$ represents the identity transformation. 
A main consequence of this scaling symmetry is that
each continuous symmetry generator \eqref{symm.generator}
gives rise to a one-parameter family of generators
$\X (\lambda u(t,x))$.
This family can be formally expanded in a Laurent series in $\lambda$,
assuming $\symmop(\cdot)$ is analytic, 
which yields a set of generators that are scaling homogeneous:
\begin{equation}\label{symm.generator.homogen}
  \X_{(j)} u(t,x) = \Phi(t,x) * \symmop_{(j)}(u(0,x)) ,
  \quad
  j \in \Nnum
\end{equation}
where $\symmop_{(j)}(\cdot)$ has homogeneity degree $j$,
as follows from 
\begin{equation}
  \symmop_{(j)}(\lambda f(x)) = \lambda^j \symmop(f(x)) . 
\end{equation}

Hereafter, 
only continuous symmetries that are scaling homogeneous 
will be considered for simplicity.

\section{Lie point symmetries, contact symmetries, and higher order symmetries}\label{sec:known.symms}

The Lie point symmetries, contact symmetries, and higher order symmetries
of the heat equation \eqref{heat.eqn} 
will now be summarized in the formalism of continuous symmetries
stated in Theorem~\ref{thm:symm} and Corollary~\ref{cor:symm.generator}.

\subsection{Lie point symmetries}

A Lie point symmetry in characteristic form acting on functions $u(t,x)$
has a generator given by 
\begin{equation}\label{pointsymm.generator}
  \X u = \eta(t,x,u) - \xi(t,x,u) u_x - \tau(t,x,u) u_t
\end{equation}  
corresponding to the infinitesimal point transformation
$t\to t^\dagger = t + \epsilon\, \tau(t,x,u)+ O(\epsilon^2)$,
$x\to x^\dagger = x + \epsilon\, \xi(t,x,u) + O(\epsilon^2)$,
$u\to u^\dagger = u + \epsilon\, \eta(t,x,u) + O(\epsilon^2)$
acting in $(t,x,u)$ space.
This infinitesimal transformation is most commonly described by the vector field
$\mathbf{v} = \xi\partial_x + \tau\partial_t+ \eta\partial _u$. 

The Lie point symmetries of the heat equation are well known
\cite{Olv-book,Blu.Anc-book,Blu.Che.Anc-book}
to comprise six generators (one of which is an infinite family)
in addition to the scaling generator, 
which are listed in Table~\ref{table:point.symms}.
Each generator can be expressed as a linear differential operator
acting on solutions $u(t,x)$.
From Corollary~\ref{cor:symm.generator},
a corresponding continuous symmetry generator can be obtained through the relation \eqref{symm.generator}. 
For example, consider time translations $t\to t^\dagger = t+\epsilon$
and space translations $x\to x^\dagger = x+\epsilon$.
Their generators are $\X u = - u_t$ and $\X u = -u_x$, 
and so by putting $f(x)=u(0,x)$, 
\begin{equation}
\begin{aligned}
- u_x = -\partial_x \Phi(t,x) * f(x) 
& = -\int_{-\infty}^{\infty} \partial_x \Phi(t,x-y)  f(y)\,dy \\
& = \int_{-\infty}^{\infty} \partial_y \Phi(t,x-y)  f(y)\,dy
= -\int_{-\infty}^{\infty} \Phi(t,x-y)  \partial_y f(y)\,dy  \\
& = - \Phi(t,x) * f'(x)
\end{aligned}
\end{equation}
with the use of integration by parts
together with the decay property of the fundamental solution,
$\Phi(t,\pm\infty)=0$ for $t>0$;
similarly,
\begin{equation}
\begin{aligned}
- u_t = -\partial_t \Phi(t,x) * f(x) 
& = -\int_{-\infty}^{\infty} \partial_t \Phi(t,x-y)  f(y)\,dy \\
& = - \int_{-\infty}^{\infty} (-\partial_y)^2 \Phi(t,x-y)  f(y)\,dy
= -\int_{-\infty}^{\infty} \Phi(t,x-y)  \partial_y^2 f(y)\,dy  \\
& = - \Phi(t,x) * f''(x)
\end{aligned}
\end{equation}
by using $\Phi_t = \Phi_{xx}$. 
This yields the respective operators
$\symmop = -\partial_x$ and $\symmop = -\partial_x^2$,
which are linear differential operators.

The operators $\symmop$ corresponding to each of the non-scaling Lie point symmetries
are shown in Table~\ref{table:point.symms}.
(Derivations are provided in Appendix~\ref{app:pointsymm}.)
Note that every Lie point symmetry belongs to the 6-parameter family
\begin{equation}
  \symmop = c_0 + c_1 x +c_2 x^2 + c_3 \partial_x + c_4 x\partial_x +c_5 \partial_x^2
\end{equation}
where $\symmop=1$ generates the scaling symmetry \eqref{scaling}.

\begin{table}[ht!]
\caption{
Generators of non-scaling Lie point symmetries of the heat equation
}\label{table:point.symms}
\hbox{\hspace{-0.5in}  
\begin{tabular}{l||c|c|c|l}
Name & $\xi\partial_x +\tau\partial_t +\eta\partial_u$ & $\X u$ & $\symmop$ & Type
\\
\hline\hline
space trans. 
& $\partial_x$
& $-u_x$
& $-\partial_x$
& linear differential
\\
time trans. 
& $\partial_t$
& $-u_t= -u_{xx}$
& $-\partial_x^2$
& linear differential
\\
dilation
& $x\partial_x + 2t\partial_t$
& $-xu_x -2tu_t$
& $-x\partial_x$
& linear differential
\\
Galilean
& $-2t\partial_x +xu\partial_u$
& $2t u_x + xu$
& $x$
& multiplicative
\\
inversion
& $-4tx\partial_x -4t^2\partial_t +(x^2 + 2t)u\partial_u$
& $4tx u_x +4t^2u_t +(x^2 + 2t)u$
& $x^2$
& multiplicative
\\
\hline
elementary
& $v(t,x)\partial_u$,
\quad
$v_t = v_{xx}$
& $v(t,x)$
& $v(0,x)$
& constant
\\
\hline
\end{tabular}
}
\end{table}

\subsection{Lie contact symmetries}

A Lie contact symmetry is a generalization of Lie point symmetries
where the transformations on the variables $(t,x,u)$ involve the derivatives $u_t,u_x$,
such that the space $(t,x,u,u_t,u_x)$ is mapped into itself (see e.g.\ \Ref{Blu.Anc-book}). 
The generator of a Lie contact symmetry in characteristic form acting on functions $u(t,x)$
is simply 
\begin{equation}\label{contactsymm.generator}
  \X u = W(t,x,u,u_t,u_x) , 
\end{equation}  
which corresponds to the infinitesimal contact transformation
\begin{equation}
  \begin{aligned}
(t,x,u,u_t,u_x) \to (t^\dagger,x^\dagger,u^\dagger,u_t^\dagger,u_x^\dagger)
    = & (t,x,u,u_t,u_x)  + \epsilon\,(-W_{u_t},-W_{u_x},W - u_t W_{u_t} - u_x W_{u_x},
    \\&\qquad
    W_t + u_t W_u,W_x + u_x W_u) + O(\epsilon^2) . 
  \end{aligned}
\end{equation}
If $W$ is linear in $u_t$ and $u_x$ then the generator \eqref{contactsymm.generator}
reduces to the form \eqref{pointsymm.generator} describing a Lie point symmetry.
Thus, the generator of a genuine Lie contact symmetry must have some nonlinear dependence on $u_t,u_x$. 

The heat equation \eqref{heat.eqn} does not possess any genuine contact symmetries
\cite{CRC-book}.

\subsection{Composition of Lie point symmetries}

A Lie contact symmetry can be viewed as a first-order symmetry
in the sense that its generator \eqref{contactsymm.generator}
contains the variables $u_t,u_x$.
This extension of point symmetries has a well-known generalization that 
allows a generator in characteristic form
to depend on higher-order $x$-derivatives:
\begin{equation}\label{highersymm.generator}
  \X u = W(t,x,u,\partial_xu,\ldots,\partial_x^ru),
  \quad
  r> 2
\end{equation}
which implicitly contains dependence on $t$-derivatives 
through the heat equation \eqref{heat.eqn},
namely $u_{xx} = u_t$.
(In particular, if $r=2$, then 
$W(t,x,u,u_x,u_{xx}) = W(t,x,u,u_x,u_t)$ reduces to the form for the generator of a Lie contact symmetry.)
The higher symmetries of the heat equation are summarized in \Ref{CRC-book}
and comprehensively reviewed in \Ref{Kov.Pop.2023}. 

One way of obtaining higher-order symmetries of the heat equation
is through compositions of point symmetry operators. 
The results for initial-data operators $\symmop$  in Table~\ref{table:point.symms}
show that all point symmetries can be obtained from linear combinations of
a Galilean symmetry $\symmop_1=x$,
a space translation symmetry $\symmop_2=-\partial_x$, and their two-fold compositions.
In particular,
$-(\symmop_2)^2= -\partial_x^2$ produces a time translation symmetry;
$(\symmop_1)^2 = x^2$ produces an inversion symmetry,
$\symmop_1 \symmop_2 = -x\partial_x$ gives a dilation symmetry,
and $\symmop_2 \symmop_1 =-1 -x\partial_x$ gives a dilation symmetry plus a scaling symmetry. 

Three-fold compositions yield the second-order symmetries \eqref{highersymm.generator}
shown in Table~\ref{table:composition.3point.symms}
(as obtained by the method illustrated in Appendix~\ref{app:pointsymm}). 
These symmetries exhaust all higher-order symmetries given by functions $W$
that have scaling homogeneity $1$ and differential order $r=3$.

\begin{table}[ht!]
\centering
\caption{
Three-fold compositions of Lie point symmetry operators of the heat equation
}\label{table:composition.3point.symms}
\begin{tabular}{c|c}
$\symmop$ & $W$ 
\\
\hline\hline
$(\symmop_2)^3 = -\partial_x^3$
& $-u_{xxx}$
\\
$\symmop_1(\symmop_2)^2 = x\partial_x^2$
& $2 t u_{xxx} + x u_{xx}$
\\
$(\symmop_1)^2 \symmop_2 = -x^2 \partial_x$
& $-4 t^2 u_{xxx} - 4 t x u_{xx}  - (x^2 + 2 t) u_x$
\\
$(\symmop_1)^3 = x^3$
& $8 t^3 u_{xxx} + 12 t^2 x u_{xx} + 6 t (x^2 + 2 t) u_x  + x (x^2 + 6 t) u$
\\
\hline
\end{tabular}
\end{table}

Linear combinations of a general $n$-fold composition of
the Galilean symmetry $\symmop_1=x$
and the space translation symmetry $\symmop_2=-\partial_x$
yields all local symmetry operators that are linear and have differential order $n$.  
A basis for these operators consists of
\begin{equation}
  \symmop_{m,n} = x^m \partial_x^{n-m},
  \quad
  m=0,1,2,\ldots,n . 
\end{equation}
The corresponding higher-order symmetries (for $n\geq 3$)
are given by the functions
\begin{equation}
  W_{m,n} = (x + 2t\partial_x)^m \partial_x^{n-m} u,
  \quad
  m=0,1,2,\ldots,n . 
\end{equation}
A natural question, which will be addressed next, 
is whether these symmetries constitute 
all higher-order symmetries of the form \eqref{highersymm.generator}.

\subsection{Higher-order local symmetries}

The usual approach to classifying
higher-order symmetries \eqref{highersymm.generator} for linear PDEs
consists of starting from the most general form for the symmetry generator 
with a fixed differential order, 
and then using a descent argument to show that the generator is
a linear combination of compositions of point symmetry generators.
For the heat equation \eqref{heat.eqn},
the classification can be considerably simplified
by using the Fourier transform \eqref{symm.generator.FT}
for the symmetry generator \eqref{symm.generator} in Corollary~\ref{cor:symm.generator}.
This leads to the following result.

\begin{thm}\label{thm:classify.linear.local.symm}
Any linear higher-order local symmetry operator $Xu = \Dop u$ of differential order $r>2$
for the heat equation \eqref{heat.eqn}
has the form
\begin{equation}\label{higher.symm.Dop}
  \Dop = P_r(x +2t\partial_x) +P_{r-1}(x +2t\partial_x)\partial_x +\cdots + P_0(x+2t\partial_x)\partial_x^r
\end{equation}
where each $P_j(\xi)$ is a polynomial in $\xi$ of degree at most $j$. 
\end{thm}

The proof is left to the next subsection.
To continue with the classification, 
observe that each term in $\Dop$ is a linear combination of compositions 
of the Galilean operator $x +2t\partial_x$
and the space translation operator $\partial_x$.
Therefore, this establishes directly that the heat equation has no genuine
linear higher-order local symmetries \eqref{highersymm.generator}
beyond compositions of point symmetry operators.

A final question is whether there are higher-order symmetries \eqref{highersymm.generator}
that are given by nonlinear functions $W$.
This has been answered in the negative in \Ref{Kov.Pop.2023}
using the Shapovalov-Shirokov theorem \cite{Sha.Shi}
on local symmetries of linear evolution equations.
The proof of the latter theorem is somewhat lengthy and technical. 
In contrast,
a very simple classification proof arises from Corollary~\ref{cor:symm.generator} 
for the case when $W$ is scaling homogeneous. 

Consider a nonlinear function $W$ of scaling homogeneity degree $j$
and differential order $r$,
whereby each term of $W$ contains a product of $j$ factors
$\partial_x^{r_1\mathstrut} u$, $\ldots$, $\partial_x^{r_j\mathstrut} u$,
with differential orders $0\leq r_1\leq r$, $\ldots$, $0\leq r_j\leq r$
such that $r_1+\cdots+r_j=r$. 
On one hand,
the Fourier transform of such a term will be an expression that contains
a product of exponentials $e^{-k_1^2t}\cdots e^{-k_j^2t}$
coming from the Fourier transforms 
$\widehat{\partial_x^{r_1\mathstrut} u} = (ik_1)^{r_1} \hat{u}(k_1)$, $\ldots$, $\widehat{\partial_x^{r_j\mathstrut} u} = (ik_j)^{r_j} \hat{u}(k_j)$
where each $\hat{u}$ is given by expression \eqref{FT.convol}.
On the other hand,
the Fourier transform of the symmetry generator \eqref{symm.generator}
in Corollary~\ref{cor:symm.generator}
yields
$e^{-k^2t} \widehat{\symmop(f(x))}$,
which contains only a single exponential $e^{-k^2t}$,
where $f(x) = u(0,x)$. 
This implies that $j=1$,
and hence $W$ scales linearly under the scaling symmetry \eqref{scaling}.
Therefore, $W= \Dop u$ where $\Dop$ is a linear differential operator of order $r$.

\subsection{Proof of the classification}

Because $\Dop$ is a linear local differential operator of order $r>2$,
the corresponding operator $\symmop$ likewise
must be a linear local differential operator of the same order,
which will thus have the form
\begin{equation}\label{local.symmop}
  \symmop = P_r(x) + P_{r-1}(x)\partial_x +\cdots + P_0(x)\partial_x^r ,
  \quad
  r>2 
\end{equation}
where each $P_j(x)$ is a smooth function. 
Now consider the Fourier transform representation of the symmetry generator
$\X u = \Dop u$ arising from Corollary~\ref{cor:symm.generator}: 
\begin{equation}\label{Dop.u}
  \Dop u = \frac{1}{2\pi}\int_{-\infty}^{\infty} e^{-k^2 t} e^{ikx} \widehat{\symmop(f(x))} \,dk,
  \quad
  f(x) = u(0,x)
\end{equation}
where
\begin{equation}\label{local.symmop.FT}
  \widehat{\symmop(f(x))}
  = \int_{-\infty}^{\infty} \sum_{j=0}^{r} P_j(x)(\partial_x^{r-j}f(x)) e^{-ikx}\, dx
  =   \sum_{j=0}^{r} P_j(i\partial_k) \big( (ik)^{r-j} \hat f(k) \big) , 
\end{equation}
which follows from the Fourier transform rules
$\widehat{x g(x)} = i\partial_k \hat g(k)$
and
$\widehat{\partial_x g(x)} = ik \hat g(k)$. 

Substitution of expression \eqref{local.symmop.FT} 
into the Fourier representation \eqref{Dop.u},
followed by integration by parts
and use of
$-i\partial_k(e^{-k^2 t} e^{ikx})= (x + 2t i k) (e^{-k^2 t} e^{ikx})
= (x + 2t\partial_x) (e^{-k^2 t} e^{-ikx})$, 
yields
\begin{equation}
  \begin{aligned}
    \Dop u & = \frac{1}{2\pi}\sum_{j=0}^{r} \int_{-\infty}^{\infty}
    e^{-k^2 t} e^{ikx} P_j(i\partial_k) \big( (ik)^{r-j} \hat f(k) \big) dk \\
    & = \frac{1}{2\pi}\sum_{j=0}^{r} \int_{-\infty}^{\infty} 
    (ik)^{r-j} \hat f(k) P_j(-i\partial_k)\big( e^{-k^2 t} e^{ikx} \big) dk \\
    & = \frac{1}{2\pi}\sum_{j=0}^{r} \int_{-\infty}^{\infty} 
    (ik)^{r-j} \hat f(k) P_j(x + 2t\partial_x)\big( e^{-k^2 t} e^{ikx} \big) dk \\
    & = \frac{1}{2\pi}\sum_{j=0}^{r} P_j(x + 2t\partial_x) \int_{-\infty}^{\infty} 
    (ik)^{r-j} \hat f(k) e^{-k^2 t} e^{ikx} \, dk \\
    & = \sum_{j=0}^{r} P_j(x + 2t\partial_x) \partial_x^{r-j} u  . 
  \end{aligned}
\end{equation}

To conclude the proof,
observe that $P_j(x + 2t\partial_x) \partial_x^{r-j} u$ will be
local with differential order $r\geq 0$ 
if and only if $P_j(\xi)$ is a polynomial in $\xi$ with degree $j\leq r$.

\section{General symmetry operator of the heat equation}\label{sec:mainresult}

As shown by the general formulation in Theorem~\ref{thm:symm},
combined with the discussion following Theorem~\ref{thm:classify.linear.local.symm}, 
the continuous symmetries of the heat equation \eqref{heat.eqn} are not exhausted
by Lie point symmetries and higher-order local symmetries. 
An explicit form for all of the continuous symmetries
is best seen from the Fourier representation given in Theorem~\ref{thm:symm.FT},
where each continuous symmetry corresponds to a Fourier-space operator
$\tilde\symmop$.

Here these operators $\tilde\symmop$ will be taken to be scaling homogeneous
with degree $j$, denoted $\tilde\symmop_{(j)}$,
analogously to $\symmop_{(j)}$.
Let $\hat f(k)$ be the Fourier transform of initial data $f(x)=u(0,x)$ for the heat equation,
whereby $\hat f(k)$ is a tempered distribution in the space $\S'(\Rnum)$. 

The simplest type of Fourier-space operator is constant,
as given by a fixed function in $\S'$, 
\begin{equation}
  \tilde\symmop_{(0)}(\hat f(k)) = \functop(k) , 
\end{equation}
which yields the symmetry generator
\begin{equation}
  \X_{(0)} \hat u(t,k) =  e^{-k^2t} \functop(k)  \equiv \hat v(t,k) . 
\end{equation}
This corresponds to an elementary infinitesimal point symmetry 
\begin{equation}
  \X_0 u = v(t,x) 
\end{equation}
from relation \eqref{symm.initialdata.FT},
where $v_t = v_{xx}$.
The resulting continuous symmetry transformation is simply the superposition symmetry
$u \to u + \epsilon v$.

\subsection{Linear operators}

The next simplest type of Fourier-space operator is given by
a multiplicative (linear) operator: 
\begin{equation}\label{mult.op.FT}
  \tilde\symmop_{(1)}(\hat f(k)) = \functop(ik) \hat f(k) 
\end{equation}
where $\functop(ik)$ is any function whose product with $\hat f(k)$ belongs to $\S'$. 
This yields 
\begin{equation}
  \X_{(1)} \hat u(t,k) = e^{-kt^2} \functop(ik) \hat f(k)
  = \functop(ik) \hat u(t,k) , 
\end{equation} 
which, by relation \eqref{symm.generator.FT}, 
formally corresponds to a continuous symmetry generator 
\begin{equation}\label{mult.generator}
  \X_{(1)} u = \functop(\partial_x) u . 
\end{equation}

A basic example consists of taking $\functop(\cdot)$ to be any polynomial function. 
The resulting generator \eqref{mult.generator} gives 
a higher-order infinitesimal local symmetry
whose differential order is the polynomial degree of the function.
In particular,
$\functop(ik)= (ik)^r$ for a positive integer $r$
gives
\begin{equation}
  \X_{(1)} u = \partial_x^r u . 
\end{equation}

Another basic example is a Laurent polynomial, 
the simplest one being $\functop(ik) = 1/(ik)$.
This yields a generator \eqref{mult.generator} that represents
a nonlocal infinitesimal symmetry.
Specifically,
$2/(ik)$ viewed as a principle-value distribution
is the Fourier transform of the sign function $\sgn(x)$,
and so $P(ik)\hat f(k) = \hat f(k)/(ik)$ is the Fourier transform of the convolution
\begin{equation}\label{Dxinv}
\tfrac{1}{2}f(x)*\sgn(x)
= \tfrac{1}{2} \int_{-\infty}^{x} f(y)\,dy - \tfrac{1}{2} \int_{x}^{\infty} f(y)\,dy
\equiv \partial_x^{-1} f(x)
\end{equation}
provided that these integrals are finite. 
In particular, when $\int_{-\infty}^{\infty} f(x)\,dx = \hat f(0)$ is finite,
where $f(x)$ may be either a function or a distribution,
then $\hat f(k)/(ik)$ will be a tempered distribution,
and both of the preceding integrals can be expressed alternatively as
$\partial_x^{-1} f(x) = \int_{-\infty}^{x} f(y)\,dy - \tfrac{1}{2} \hat f(0)
= - \int_{x}^{\infty} f(y)\,dy + \tfrac{1}{2}\hat f(0)$.
As a consequence, 
\begin{equation}
  \X_{(1)} \hat u(t,k) = e^{-kt^2} \hat f(k)/(ik)
\end{equation}  
will be the Fourier transform of 
$\Phi(t,x) * f(x) * \tfrac{1}{2}\sgn(x) = \tfrac{1}{2}\sgn(x) * \Phi(t,x) * f(x)$
by commutativity and associativity of convolution.
This yields the continuous symmetry generator
\begin{equation}
  \begin{aligned}
  \X_{(1)} u = \partial_x^{-1} u(t,x)
  & = \tfrac{1}{2} \int_{-\infty}^{x} u(t,y)\,dy - \tfrac{1}{2} \int_{x}^{\infty} u(t,y)\,dy \\
  & = \int_{-\infty}^{x} u(t,y)\,dy - \tfrac{1}{2} \hat f(0)
  = - \int_{x}^{\infty} u(t,y)\,dy + \tfrac{1}{2} \hat f(0) . 
  \end{aligned}
\end{equation}

For a Laurent monomial with degree $r$, $\functop(ik) = 1/(ik)^r$, 
the continuous symmetry generator \eqref{mult.generator}
will be formally the $r$-fold convolution of $\tfrac{1}{2}\sgn(x)$ with $u(t,x)$,
which can be expressed as $\X_{(1)} u = (\partial_x^{-1})^r u(t,x)$
in terms of the integral operator \eqref{Dxinv}. 
This can be made well-defined by regularizing the multi-integral operator
so it is consistent with the inverse Fourier transform of $1/(ik)^r$
as a principle-value distribution,
which is given by $\tfrac{1}{2(r-1)!}\sgn(x) x^{r-1}$,
thereby yielding the infinitesimal nonlocal symmetry
\begin{equation}\label{multi-integral}
  \X_{(1)} u = (\partial_x^{-1})^r u(t,x)
= \tfrac{1}{2(r-1)!} \Big( \int_{-\infty}^{x} (x-y)^{r-1} u(t,y)\,dy
  - \int_{x}^{\infty} (x-y)^{r-1} u(t,y)\,dy \Big) . 
\end{equation}

Thus, the class of generators \eqref{mult.generator}
yields a wide set of nonlocal continuous symmetries.

Further simple types of Fourier-space linear operators consist of pseudo-differential operators 
\begin{equation}\label{linear.op.FT}
  \tilde\symmop_{(1)}(\hat f(k)) = \functop(i\partial_k) \hat f(k) . 
\end{equation}
If $\functop(\cdot)$ is a polynomial, then $\functop(i\partial_k)$
is a linear differential operator with respect to $k$,
which will automatically be well-defined on $\S'$. 
The corresponding infinitesimal symmetry will be
a linear combination of compositions of Galilean symmetry operators,
$\X_{(1)} u = P(x+2t\partial_x) u$, 
similarly to the first part of the proof of Theorem~\ref{thm:classify.linear.local.symm}.
For example,
$\functop(i\partial_k) = (i\partial_k)^r$ where $r$ is a positive integer
gives
\begin{equation}
  \X_{(1)} u = (x+2t\partial_x)^r u . 
\end{equation}
If $\functop(\cdot)$ is a Laurent polynomial of negative degree,
then $\functop(i\partial_k)$ is an integral operator which has a natural meaning
given by the duality between Fourier transforms and inverse transforms.
For the simplest example $\functop(i\partial_k) = (i\partial_k)^{-1}$, 
duality with the operator \eqref{Dxinv} directly gives
\begin{equation}
  (i\partial_k)^{-1}\hat f(k) 
  = \tfrac{1}{2i} \Big( \int_{-\infty}^{k} \hat f(y)\,dy - \int_{k}^{\infty} \hat f(y)\,dy \Big)
  = \tfrac{1}{2i} \sgn(k) * \hat f(k) , 
\end{equation}
and thus
\begin{equation}
  \X_{(1)}\hat u(t,k) = e^{-k^2t} (i\partial_k)^{-1}\hat f(k) 
  = e^{-k^2t} \tfrac{1}{2i} \Big( \int_{-\infty}^{k} \hat f(y)\,dy - \int_{k}^{\infty} \hat f(y)\,dy \Big)  . 
\end{equation}
The corresponding continuous symmetry generator is thereby 
\begin{equation}
  \X_{(1)} u(t,x) = \Phi(t,x) *( f(x)/x )
\end{equation}
where the convolution is a principle-value integral when $f(0)\neq0$. 
Note that this generator can be viewed as a formal right-inverse of
$x+2t\partial_x$ acting on $u$,
since $(x+2t\partial_x)\big( \Phi(t,x) *(f(x)/x) \big) = \Phi(t,x) * f(x) = u$.
A more general example is a Laurent monomial 
$\functop(i\partial_k) = ((i\partial_k)^{-1})^r$
where $r$ is a positive integer,
which leads to
\begin{equation}\label{X.FT.multi-integral}
  \begin{aligned}
    \X_{(1)}\hat u(t,k) & = e^{-k^2t} ((i\partial_k)^{-1})^r\hat f(k) \\
    & = e^{-k^2t} \tfrac{1}{2i^r(r-1)!} \Big(
    \int_{-\infty}^{k} (k-y)^{r-1} \hat f(y)\,dy - \int_{k}^{\infty} (k-y)^{r-1} \hat f(y)\,dy \Big)
    \end{aligned}
\end{equation}
by duality with the generator \eqref{multi-integral}.
This corresponds to a nonlocal continuous symmetry generator 
\begin{equation}\label{X.nonlocal}
  \X_{(1)} u(t,x) = \Phi(t,x) *( f(x)/x^r ) , 
\end{equation}
which formally represents a right-inverse of $(x+2t\partial_x)^r$ acting on $u$.

Finally, 
the most general type of Fourier-space linear operator having homogeneity degree $1$
has the form
\begin{equation}\label{deg_1.op.FT}
  \tilde\symmop_{(1)}(\hat f(k)) = \functop(ik,i\partial_k) \hat f(k) . 
\end{equation}
For a polynomial function
\begin{equation}\label{P.polynom}
  P(\xi,\zeta) = \sum_{n,m=0}^{r} c_{n,m} \xi^n \zeta^m
\end{equation}
with constant coefficients $c_{n,m}$ where $r$ is a positive integer,
the operator \eqref{deg_1.op.FT} is a composition of multiplicative operators $ik$
and differential operators $i\partial_k$,
giving
\begin{equation}
  \X_{(1)}\hat u(t,k) = e^{-k^2t} \sum_{n,m=0}^{r} c_{n,m} (ik)^n (i\partial_k)^m \hat f(k) . 
\end{equation}
The corresponding continuous symmetry generator is given by 
\begin{equation}
  \X_{(1)} u = \sum_{n,m=0}^{r} c_{n,m} \partial_x^n (x+2t\partial_x)^m u 
\end{equation}
as shown by the first part of the proof of Theorem~\ref{thm:classify.linear.local.symm}.
This is a higher-order infinitesimal local symmetry when $r>1$.
For a Laurent function of negative degree
\begin{equation}
  P(\xi,\zeta) = \sum_{n,m=-r}^{0} c_{n,m} \xi^n \zeta^m
\end{equation}
with constant coefficients $c_{n,m}$ where $r$ again is a positive integer,
the operator \eqref{deg_1.op.FT} gives 
\begin{equation}
  \X_{(1)}\hat u(t,k) = e^{-k^2t} \sum_{n,m=0}^{r} c_{n,m} (ik)^{-n} (i\partial_k)^{-m} \hat f(k) , 
\end{equation}
with each term being similar to the nonlocal generator \eqref{X.FT.multi-integral}.
Duality shows that this yields the continuous symmetry generator
\begin{equation}\label{X.nonlocal.deg_1}
  \X_{(1)} u = \sum_{n,m=0}^{r} c_{n,m}  \Phi(t,x) *\big( (\partial_x^{-1})^n(f(x)/x^m) \big)
\end{equation}
where
\begin{equation}
  (\partial_x^{-1})^n (f(x)/x^m)
  = \tfrac{1}{2(n-1)!} \Big( \int_{-\infty}^{x} (x-y)^{n-1} y^{-m} f(y)\,dy
  - \int_{x}^{\infty} (x-y)^{n-1} y^{-m} f(y)\,dy \Big) . 
\end{equation}
Similarly to the generator \eqref{X.nonlocal},
here the generator \eqref{X.nonlocal.deg_1} can be expressed formally as
\begin{equation}
\X_{(1)} u = \sum_{n,m=0}^{r} c_{n,m}  (\partial_x^{-1})^n  ((x+2t\partial_x)^{-1})^m u , 
\end{equation}
since the terms satisfy the relation 
\begin{equation}
 \begin{aligned}
& (x+2t\partial_x)^m \partial_x^n  \big( \Phi(t,x) *\big( (\partial_x^{-1})^n (f(x)/x^m) \big) \big) \\
& =(x+2t\partial_x)^m \big( \Phi(t,x) *\big( f(x)/x^m \big) \big) 
= \Phi(t,x) * \big( x^m \big( f(x)/x^m \big) \big) = u
 \end{aligned}
\end{equation}
for $m,n \geq0$.

\subsection{Nonlinear operators}

All of the preceding types of Fourier-space operators have been linear. 
A nonlinear type consists of polynomial operators, 
which are linear combinations of homogeneous monomial operators:
$\tilde\symmop_{(j+1)}(\hat f(k))$,
$j\geq 1$. 

As one main example,
consider multiplicative-differential operators
\begin{equation}\label{mult-diff.op.FT}
  \tilde\symmop_{(j+1)}(\hat f(k)) =
  \big( \functop_{1}(ik,i\partial_k) \hat f(k) \big)\cdots\big( \functop_{j+1}(ik,i\partial_k) \hat f(k) \big)
\end{equation}
where each $\functop_{l}(ik,i\partial_k)$, $\l=1,\ldots,j+1$, is a polynomial function \eqref{P.polynom}. 
Such operators \eqref{mult-diff.op.FT} will be well defined on $\S'(\Rnum)$ provided
$\hat f(k)$ satisfy certain conditions.
For instance, 
suppose $\hat f(k)$ is a smooth function with slow increase
(namely, every derivative of $\hat f(k)$ is polynomially bounded).
Then $\functop_{l}(ik,i\partial_k)$ is likewise a smooth function with slow increase,
and products of such functions are automatically in $\S'(\Rnum)$ \cite{Mul-book}. 
This gives
\begin{equation}
  \X_{(j+1)} \hat u(t,k) = e^{-kt^2}
  \big( \functop_{1}(ik,i\partial_k) \hat f(k) \big)\cdots\big( \functop_{j+1}(ik,i\partial_k) \hat f(k) \big) , 
\end{equation} 
which corresponds to a nonlocal continuous symmetry generator 
\begin{equation}
  \begin{aligned}
    \X_{(j+1)} u & = \Phi(t,x) * \big( \functop_{1}(\partial_x,x) f(x) \big) * \cdots * \big( \functop_{j+1}(\partial_x,x) f(x) \big) 
  \end{aligned}
\end{equation}
having homogeneity degree $j+1 >1$. 
This stands in novel contrast to local infinitesimal symmetries,
all of which are linear. 

Another main example consists of convolution operators
\begin{equation}\label{convol.op.FT}
  \tilde\symmop_{(j+1)}(\hat f(k)) =
    \big( \functop_{1}(ik,i\partial_k) \hat f(k) \big) * \cdots * \big( \functop_{j+1}(ik,i\partial_k) \hat f(k) \big)
\end{equation}
where $\functop_{l}(ik,i\partial_k)$ and $\hat f(k)$ have the same properties
as in the previous operator. 
This gives
\begin{equation}
  \X_{(j+1)} \hat u(t,k) = e^{-kt^2}
  \big( \functop_{1}(ik,i\partial_k) \hat f(k) \big)* \cdots * \big( \functop_{j+1}(ik,i\partial_k) \hat f(k) \big) , 
\end{equation} 
which is nonlocal in Fourier space,
in contrast to all of the preceding generators.
The corresponding continuous symmetry generator is given by 
\begin{equation}
  \begin{aligned}
    \X_{(j+1)} u & = \Phi(t,x) * \big( \big(\functop_{1}(\partial_x,x) f(x)\big)\cdots \big(\functop_{j+1}(\partial_x,x) f(x)\big) \big) , 
  \end{aligned}
\end{equation}
which is of homogeneity degree $j+1>1$
and has nonlocal dependence on $u$. 

These examples show that, once nonlocal symmetry generators are considered,
the set of continuous symmetries includes a wide subset of nonlinear symmetries,
which are completely absent in the subset the local symmetries.

\section{Algebra of continuous symmetry operators}\label{sec:algebra}

Linearity of the heat equation \eqref{heat.eqn} directly implies that
the composition of any finite number of continuous symmetry generators
is again a generator of a continuous symmetry.
In particular,
in terms of the operators $\symmop$ shown in Corollary~\ref{cor:symm.generator},
the composition of two continuous symmetry generators
$\X_1u =\Phi(t,x) * \symmop_1(u(0,x))$ and $\X_2u =\Phi(t,x) * \symmop_2(u(0,x))$
is given by 
$\X_2(\X_1 u) = \Phi(t,x) * \symmop_2( \symmop_1(u(0,x)) )$,
which is the generator of a continuous symmetry $\X u = \symmop(u(0,x))$
where $\symmop = \symmop_2 \symmop_1$ is the composition operator.
Thus, 
the commutator of any two continuous symmetry generators is
the generator of a continuous symmetry,
\begin{equation}\label{lie.brack}
  [\X_1 u, \X_2 u] = \X_3 u 
\end{equation}
where 
\begin{equation}\label{op.commutator}
  \symmop_3 = [\symmop_1,\symmop_2] . 
\end{equation}
This operator commutator \eqref{op.commutator} also can be expressed through
the Fourier representation given in Theorem~\ref{thm:symm.FT}:
\begin{equation}
  \tilde \symmop_3
  =   [\tilde\symmop_1,\tilde\symmop_2]
\end{equation}
via the relation \eqref{symm.initialdata.FT}. 

As is well known \cite{Olv-book}, 
the symmetry algebra of Lie point symmetries of the heat equation \eqref{heat.eqn}, 
excluding the elementary (superposition) point symmetries, 
is given by the six-dimensional Galilean algebra
$\alg{g} = \alg{sl}(2,\Rnum) \ltimes \alg{h}(1,\Rnum)$
which is a semi-direct sum of subalgebras 
\begin{equation}
  \alg{sl}(2,\Rnum) =\spans(\X_\text{$t$-trans.},\X_\text{dil.},\X_\text{inv.}),
  \quad
  \alg{h}(1,\Rnum)=\spans(\X_\text{$x$-trans.},\X_\text{Gal.},\X_\text{scal.}) , 
  \end{equation}
with the latter being the Heisenberg algebra.
The generators $\X_\text{$t$-trans.}$, $\X_\text{dil.}$, $\X_\text{inv.}$, $\X_\text{$x$-trans.}$, $\X_\text{Gal.}$ are shown in Table~\ref{table:point.symms},
and $\X_\text{scal.}$ denotes the scaling symmetry \eqref{scaling}.

The Galilean algebra is a proper subalgebra of
the Lie algebra of all local linear symmetries 
$\X u = W(t,x,u,\partial_xu,\ldots,\partial_x^r u)$, $r\geq 0$. 
From Theorem~\ref{thm:classify.linear.local.symm}, 
this symmetry algebra is isomorphic to the commutator algebra of
linear differential operators \eqref{higher.symm.Dop}.
The latter is straightforward to compute by using Corollary~\ref{cor:symm.generator}.

A basis for the symmetry algebra is given by taking the polynomials $P_0,\ldots,P_r$
in the linear differential operator \eqref{higher.symm.Dop} to be monomials:
\begin{equation}\label{higher.symm.Dop.mono}
  \Dop_{r,p} = \sum_{l=0}^{r} p_l (x+2t\partial_x)^{l} \partial_x^{r-l} u 
\end{equation}
where $p_0,\ldots,p_r$ are constants.
The corresponding operator on initial data is 
\begin{equation}\label{higher.symm.Sop.mono}
  \symmop_{r,p} = \sum_{l=0}^{r} p_l x^{l} \partial_x^{r-l} . 
\end{equation}
Note that $x$ and $\partial_x$ generate the Heisenberg algebra $\alg{h}(1,\Rnum)$.
General operators given by linear combinations of $x^{q} \partial_x^{r}$,
with $q,r\geq 0$, 
form a Lie algebra under commutation, which is known as the Weyl algebra $W_1$.
(See \Ref{Kov.Pop.2023} for further discussion.)

Commuting two operators of the form \eqref{higher.symm.Sop.mono} yields,
as shown in Appendix~\ref{app:commutator}, 
\begin{equation}\label{S.commutator}
  [\symmop_{r,p},\symmop_{r,q}] = \sum_{m=0}^{r-1} \symmop_{2m,s(p,q)}
\end{equation}
where 
\begin{equation}
  \symmop_{2m,(p,q)} =\sum_{n=0}^{2m} s(p,q)_{m,n}  x^{n} \partial_x^{2m-n}
\end{equation}
with $l_\pm$ and $m_\pm$ given by expressions \eqref{m.l.vals}
and
\begin{equation}\label{s.coeffs}
s(p,q)_{m,n}  =  \sum_{l=l_- +\max(0,m_+-m)}^{l_+ +\min(0,m-m_+)} (p_{l} q_{r+n-l-m} - p_{r+n-l-m} q_{l}) \binom{r-l}{r-m} \frac{(r+n-l-m)!}{(n-l)!} . 
\end{equation}
Hence, this commutator gives the following result.

\begin{thm}\label{higher.symm.brack}
The Lie bracket of higher-symmetries of order $r>1$
described by linear differential operators \eqref{higher.symm.Dop.mono}
is given by 
\begin{equation}
[\Dop_{r,p} u,\Dop_{r,q} u] =
\sum_{m=0}^{r-1} \Dop_{2m,(p,q)} u
\end{equation}  
where
\begin{equation}
  \Dop_{2m,(p,q)} =\sum_{n=0}^{2m} s(p,q)_{m,n} (x+2t\partial_x)^{n} \partial_x^{2m-n}
\end{equation}
is a linear differential operator of order $2m$,
whose coefficients $s(p,q)$ are given by expression \eqref{s.coeffs}. 
\end{thm}

This Lie bracket agrees with the result stated in Ref.~\cite{Kov.Pop.2023} without proof.

\section{Concluding remarks}\label{sec:remarks}

The present work has developed a general framework
for continuous symmetries of linear PDEs 
and applied it to the one-dimensional heat equation \eqref{heat.eqn}
as an illustrative example.
This framework enables formulating all continuous symmetry generators
in terms of operators acting on initial data.

As main results, 
an easy derivation of the generators of 
all point, contact, and higher-order linear local symmetries is obtained, 
along with an explicit representation of their algebra. 
In addition, wide subsets of nonlocal linear symmetry generators
and, more strikingly, nonlinear symmetry generators
are readily written out in terms of explicit classes of initial-data operators.
Existence of concrete nonlinear symmetries, in particular, is a novel result.
The framework and results have a straightforward extension
to the multi-dimensional heat equation \cite{inprogress}.

Other important linear PDEs can be treated within this general framework,
including the Schr\"odinger equation, wave equation, Airy equation, Dirac's equation,
and Maxwell's equations in vacuum.
Nonlinear PDEs that possess a linearization mapping are also encompassed.
Necessary and sufficient criteria for existence of such mappings
are given by Bluman's symmetry method \cite{Blu.Che.Anc-book},
while an explicit construction of the mapping is provided by
a related conservation law method \cite{Anc.Blu.Wol,Blu.Che.Anc-book}.

An important goal for future work will be to give a fully rigorous development of
the general framework within the setting of Fourier theory of tempered distributions.
This will enable, in particular, an explicit description of all continuous symmetry generators of linear PDEs.

\appendix
\section{Derivation of point symmetry operators on initial data}\label{app:pointsymm}

The derivation uses the Fourier transform representation in Corollary~\ref{cor:symm.generator},
which will now be applied to the point symmetry generators $\X u$
shown in Table~\ref{table:point.symms}. 

$\X_\text{Gal.}$:
\begin{equation}
\begin{aligned}
2t u_x + xu 
& = \frac{1}{2\pi} \int_{-\infty}^{\infty}
\big( 2t (ik) +x \big) e^{-k^2t} e^{ikx} \hat f(k)\, dk \\
& = \frac{1}{2\pi} \int_{-\infty}^{\infty}
\big( x e^{-k^2t} -i\partial_k e^{-k^2t} \big) e^{ikx} \hat f(k)\, dk \\
& =  \frac{1}{2\pi} \int_{-\infty}^{\infty} e^{-k^2t}
\big( x e^{ikx} \hat f(k) + i\partial_k( e^{ikx} \hat f(k)) \big) dk \\
& =  \frac{1}{2\pi} \int_{-\infty}^{\infty} e^{-k^2t} e^{ikx}\big( i\partial_k\hat f(k) \big) \, dk \\
& = \Phi(t,x) * \symmop(f(x))
\end{aligned}
\end{equation}
via integration by parts and the convolution property of Fourier transforms,
where 
\begin{equation}
\begin{aligned}
  \symmop(f(x))
  & = \frac{1}{2\pi} \int_{-\infty}^{\infty} 
  \big(  i\partial_k\hat f(k) \big) e^{ikx}\, dk \\
  & = \frac{1}{2\pi} \int_{-\infty}^{\infty} 
  ({-i}\hat f(k)) (ix) e^{ikx}\, dk \\
  & =  \frac{1}{2\pi} x \int_{-\infty}^{\infty} 
  \hat f(k) e^{ikx}\, dk \\
  & = x f(x) 
\end{aligned}
\end{equation}
after integration by parts.

$\X_\text{dil.}$:
\begin{equation}
\begin{aligned}
xu_x + 2tu_t = xu_x + 2tu_{xx}
& = \frac{1}{2\pi} \int_{-\infty}^{\infty}
\big( x (ik) +2t (-k^2) \big) e^{-k^2t} e^{ikx} \hat f(k)\, dk \\
& = \frac{1}{2\pi} \int_{-\infty}^{\infty}
\big( ix k e^{-k^2t} +k \partial_k e^{-k^2t} \big) e^{ikx} \hat f(k)\, dk \\
& =  \frac{1}{2\pi} \int_{-\infty}^{\infty} e^{-k^2t}
\big( ix k  e^{ikx} \hat f(k) - \partial_k( k e^{ikx} \hat f(k)) \big) dk \\
& =  \frac{1}{2\pi} \int_{-\infty}^{\infty} e^{-k^2t} e^{ikx}
\big( {-}\partial_k(k\hat f(k)) \big) \, dk \\
& = \Phi(t,x) * \symmop(f(x))
\end{aligned}
\end{equation}
by the previous steps,
where
\begin{equation}
\begin{aligned}
  \symmop(f(x))
  & = \frac{1}{2\pi} \int_{-\infty}^{\infty} 
  \big( -\partial_k(k \hat f(k)) \big) e^{ikx}\, dk \\
  & = \frac{1}{2\pi} \int_{-\infty}^{\infty} 
  k \hat f(k) (ix) e^{ikx}\, dk \\
  & =  \frac{1}{2\pi} x\partial_x \int_{-\infty}^{\infty} 
  \hat f(k) e^{ikx}\, dk \\
  & = x f'(x) 
\end{aligned}
\end{equation}
via integration by parts. 

$\X_\text{inv.}$: 
\begin{equation}
\begin{aligned}
4tx u_x +4t^2u_t +(x^2 + 2t)u
& = 4tx u_x +4t^2u_{xx} +(x^2 + 2t)u \\
& = \frac{1}{2\pi} \int_{-\infty}^{\infty}
\big( x^2 + 2t +4tx (ik) +4t^2 (-k^2) \big) e^{-k^2t} e^{ikx} \hat f(k)\, dk \\
& = \frac{1}{2\pi} \int_{-\infty}^{\infty}
\big(x^2 e^{-k^2t} - i2x\partial_k e^{-k^2t} -\partial_k^2 e^{-k^2t} \big) e^{ikx} \hat f(k)\, dk \\
& =  \frac{1}{2\pi} \int_{-\infty}^{\infty} e^{-k^2t}
\big( x^2  +i2x \partial_k - \partial_k^2 \big) (e^{ikx} \hat f(k))\, dk \\
& =  \frac{1}{2\pi} \int_{-\infty}^{\infty} e^{-k^2t} e^{-ikx}
\big( {-}\partial_k^2 \hat f(k) \big) \, dk \\
& = \Phi(t,x) * \symmop(f(x))
\end{aligned}
\end{equation}
again by the previous steps,
where
\begin{equation}
\begin{aligned}
  \symmop(f(x))
  & = \frac{1}{2\pi} \int_{-\infty}^{\infty} 
  \big( {-}\partial_k^2 \hat f(k) \big) e^{ikx}\, dk \\
  & = \frac{1}{2\pi} \int_{-\infty}^{\infty} 
  ({-}\hat f(k)) (ix)^2 e^{ikx}\, dk \\
  & =  \frac{1}{2\pi} x^2 \int_{-\infty}^{\infty} 
  \hat f(k) e^{ikx}\, dk \\
  & = x^2  f(x)
\end{aligned}
\end{equation}
again after integration by parts.

\section{Derivation of commutators in the Heisenberg algebra}\label{app:commutator}

To compute $[\symmop_{(r,p)},\symmop_{(r,q)}]$,
start with the product of operators
\begin{equation}
x^{l} \partial_x^{r-l}x^{l'} \partial_x^{r-l'}
= \sum_{j=0}^{\min(r-l,l')} \binom{r-l}{j} \frac{l'!}{(l'-j)!} x^{l+l'-j} \partial_x^{2r-l-l'-j} , 
\end{equation}
which holds by the Leibniz rule,
with $0\leq l\leq r$ and $0\leq l'\leq r$. 
Hence, the commutator is 
\begin{equation}\label{comm.terms}
  [\symmop_{(r,p)},\symmop_{(r,q)}]  =
  \sum_{l=0}^{r-1} \sum_{l'=1}^r (p_{l} q_{l'} - p_{l'} q_{l}) 
  \sum_{j=1}^{\min(r-l,l')} \binom{r-l}{j} \frac{l'!}{(l'-j)!} x^{l+l'-j} \partial_x^{2r-l-l'-j} . 
\end{equation}

First, change the summation index $j$ to $n=l+l'-j$
and then switch the $l'$ and $n$ summations:
\[
\sum_{l'=1}^r  \sum_{j=1}^{\min(r-l,l')} 
= \sum_{l'=1}^r\quad \sum_{n=l+\max(l+l'-r,0)}^{l+l'-1}
=\sum_{n=l}^{r+l-1}\quad \sum_{l'=1+n-l}^{\min(r,r+n-2l)} . 
\]
Next, change the summation index $l'$ to $m=n+r-l-l'$
\[
\sum_{l'=1+n-l}^{\min(r,r+n-2l)}
= \sum_{m=\max(l,n-l)}^{r-1} . 
\]
The commutator \eqref{comm.terms} becomes
\begin{equation}\label{comm.terms2}
[\symmop_{(r,p)},\symmop_{(r,q)}] = 
     \sum_{l=0}^{r-1} \sum_{n=l}^{r+l-1} \sum_{m=\max(l,n-l)}^{r-1} s_{(p,q)} x^{n} \partial_x^{2m-n}
\end{equation}
where $s_{(p,q)}$ is expression \eqref{s.coeffs}.
Now move the outer summation to the inside:
\[
\sum_{l=0}^{r-1} \sum_{n=l}^{r+l-1} 
= \sum_{n=0}^{2(r-1)} \sum_{l=\max(0,n-r+1)}^{\min(n,r-1)}
\]
and 
\[
\sum_{l=\max(0,n-r+1)}^{\min(n,r-1)}\quad \sum_{m=\max(l,n-l)}^{r-1}
= \sum_{m=m_-  + m_+}^{r-1}\quad \sum_{l=l_- +\max(0,m_+-m)}^{l_+ +\min(0,m-m_+)}
\]
where, for $r>1$, 
\begin{subequations}\label{m.l.vals}
\begin{align}
  &  m_- = \lceil(\max(0,n-r+1)-\min(n,r-1))/2\rceil,
  \\  
  & m_+ = \max(\max(0,n-r+1),\min(n,r-1)),
  \\
  & l_- =  \max(0,n-r+1),
  \quad
  l_+ = \min(n,r-1) . 
\end{align}
\end{subequations}
Finally, switch the $n$ and $m$ summations
\[
\sum_{n=0}^{2(r-1)}\quad \sum_{m=m_-  + m_+}^{r-1}
= \sum_{m=0}^{r-1}\quad \sum_{n=0}^{2m} 
\]
after expanding out $m_\pm$ into separate cases. 

These steps yield the commutator \eqref{S.commutator}.

\section*{Acknowledgements}

S.C.A.\ is supported by an NSERC Discovery grant.
The present work is inspired by the talk of R. Popovych in memorial of W. Fushchych 
at the ISNMP 2026 conference in Bad Ems, Germany.
The author thanks R. Popovych for comments that have improved
several aspects underlying the foundation of this work. 
The reviewer is thanked for suggesting numerous improvements in the presentation.

\end{document}